\documentclass[preprint,aps,showpacs,showkeys]{revtex4}

\usepackage{amsfonts}
\usepackage{amssymb,amsmath}
\usepackage{mathrsfs}
\usepackage{latexsym}
\usepackage{amsmath}
\usepackage[cp1251]{inputenc}
\usepackage{graphicx}
\usepackage{dcolumn}
\usepackage{bm}
\usepackage{color}
\usepackage{dsfont}

\renewcommand{\theequation}{\arabic{section}.\arabic{equation}}
\RequirePackage{ifthen}
\RequirePackage[pdfstartview=FitH]{hyperref}
\begin{document}
	
\title{`Physical' treatment of contact one-dimensional potentials: regularization and ultraviolet transparency}

\author{O.~Hryhorchak\footnote{e-mail: hrorest@gmail.com}}
\affiliation{Professor Ivan Vakarchuk Department for Theoretical Physics, Ivan Franko National University of Lviv, 12 Drahomanov Street, Lviv, Ukraine}
\author{V.~Pastukhov\footnote{e-mail: volodyapastukhov@gmail.com}}
\affiliation{Professor Ivan Vakarchuk Department for Theoretical Physics, Ivan Franko National University of Lviv, 12 Drahomanov Street, Lviv, Ukraine}

\date{\today}

	

\begin{abstract}
Solutions of the one-dimensional Schr\"odinger equation for a particle moving in a $\delta-\delta'-\delta''$ potential located at the origin are constructed in momentum representation. The adopted regularization procedure provides well-behaved wave functions and all their derivatives on the entire line in coordinate space, except at $x=0$. This formulation is straightforwardly generalized to a singular potential of arbitrary configuration. Properties of bound and scattering states for a physically reasonable contact potential that includes up to two derivatives of the $\delta$-function are revealed. These findings show that the ultraviolet completion of the model requires the inclusion of all momentum-quadratic terms to restore full transparency of the potential at high energies.
\end{abstract}
	
\maketitle
\section{Introduction}
Point-like (contact) interactions occupy a special place in quantum mechanics. They provide exactly solvable models that capture the universal low-energy physics of short-range forces, and are the simplest setting in which the notions of renormalization, self-adjoint extension, and effective field theory can be studied without technical overhead \cite{Albeverio2005, Seba1986a,Seba1986b}. In one dimension, the family of Hamiltonians that differ from the free one only at a single point is much richer than in higher dimensions: the Hilbert-space theory of symmetric operators gives a four-parameter $U(2)$ family of self-adjoint extensions of $-d^2/dx^2$ on $\mathbb R\setminus\{0\}$ \cite{Albeverio2005,Seba1986a,Kurasov1996,Coutinho1997}. Besides the well-known $\delta$-potential, which is characterized by a jump in the derivative of the wave function, this family contains interactions with discontinuous wave functions, usually referred to as $\delta'$-type, which have no counterparts in higher-dimensional singular-potential problems.

A naive definition of the $\delta'$-potential through the product of a discontinuous function with the derivative of the Dirac distribution is ambiguous. Different regularizations of $\delta'$ using sequences of smooth or piecewise-constant potentials yield different limiting-point interactions: from a totally opaque wall to a barrier exhibiting resonant tunneling \cite{Seba1986b,Christiansen2003,Toyama2007,Zolotaryuk2010}. Rigorous norm-resolvent results show that the limit depends on the shape of the regularizing potential \cite{Exner2001,Golovaty2010,Golovaty2012}, and a consistent mathematical definition requires distributions acting on test functions that are discontinuous at the origin \cite{Kurasov1996,Kurasov1998,Calcada2014}. Furthermore, recent investigations have revealed subtle spectral features of such regularizations: even when the approximating Schr\"odinger operators converge in the norm-resolvent sense to a semi-bounded limiting operator, they may possess negative eigenvalues diverging to minus infinity as the regularization parameter tends to zero \cite{Golovaty2025}. A physically transparent combination $-g\delta(x)+g'\delta'(x)$ has been analyzed in detail in Ref.~\cite{Gadella2009} (see also \cite{Gadella2011}), and its periodic arrays were studied in \cite{Gadella2020}; the latter models are the natural building blocks of band structures of hybrid heterostructures. Recently, contact interactions, their self-adjoint extensions, and the associated low-energy scattering were revisited in Ref.~\cite{DeSena2024}.

A different viewpoint is provided by effective field theory \cite{Wilson1971,Polchinski1984,Georgi1993,Burgess2007}. If all observable length scales are much larger than the actual range of the interaction, the potential can be replaced by a series of contact terms --- $\delta$-function and its derivatives --- whose couplings are fixed by low-energy data. In contrast, the ultraviolet divergences arising from iterating the contact terms are absorbed into the renormalized couplings. This logic underlies the modern description of nuclear forces \cite{Kaplan1996,Epelbaum2009,Lepage1997}, of universal few-body physics with large scattering length \cite{Braaten2006}, and of ultracold atomic gases \cite{Bloch2008}. The arbitrary-dimensional version of the renormalization of singular potentials was worked out in Ref.~\cite{Phillips1998}, where it was shown that a minimal-subtraction (or dimensional-regularization) prescription reproduces the results of finite-cutoff schemes at the level of observable quantities. More generally, an effective field-theory description of one-dimensional nonrelativistic particles with point-like interactions was developed in Ref.~\cite{Yong2018}, where the renormalization-group evolution of the coupling constants, the associated fixed-point structure, and the scattering amplitudes were analyzed.

Contact interactions with derivatives are not merely an academic issue. In the quasi-one-dimensional geometry of atomic waveguides, the effective even-wave interaction is the usual $\delta$-potential \cite{Olshanii1998}, whereas spin-polarized fermions interact in the odd-wave channel via a pseudopotential proportional to $\delta''$ \cite{Granger2004}. The two descriptions are connected by the Bose--Fermi duality \cite{Girardeau1960,Cheon1999,Valiente2020}, which in the language of contact interactions maps a system of bosons with $\delta$-interaction to spinless fermions with a $\delta''$-type interaction. Peculiarities of the odd-wave pseudopotential, in particular its pathological ultraviolet behavior, were discussed in Refs.~\cite{Cheon1998,Kurasov1998,AlHashimi2022}. A similar problem arises in solid-state physics, where abrupt dipole layers and heterointerfaces are modeled by $\delta'$ and higher contact terms \cite{Gadella2009,Zolotaryuk2010,Gadella2020}.

In the present paper, we construct the solutions of the Schr\"odinger equation for the contact $\delta-\delta'-\delta''$ pseudopotential directly in momentum space. Instead of fixing boundary conditions at $x=0$, we regularize the divergent integrals by subtracting the leading large-momentum asymptotics --- the minimal-subtraction scheme of EFT. The procedure yields wave functions that are smooth everywhere except at the origin, reproduces the known $\delta-\delta'$ results \cite{Gadella2009}, and extends straightforwardly to the most general contact potential. We find that the model with the $\delta''$-term of the form $-g''\,\partial_x\delta(x)\partial_x$ alone has an ultraviolet pathology (the particle is totally reflected at high energies), and that the pathology is cured by including all operators of the same order of relevance in the Wilson--Polchinski sense. The paper is organized as follows. In Sec.~II we formulate the problem and treat the $\delta-\delta'$ and $\delta-\delta'-\delta''$ potentials. Section III is devoted to the general contact potential and to the complete $\delta-\delta'-\delta''$ model obtained from moment conditions on a realistic potential. Section IV contains a summary. Technical details of the minimal-subtraction scheme are collected in the Appendix.

\section{Problem formulation in momentum space}
\begin{figure}[t]
\centerline{
\includegraphics[width=0.475\textwidth]{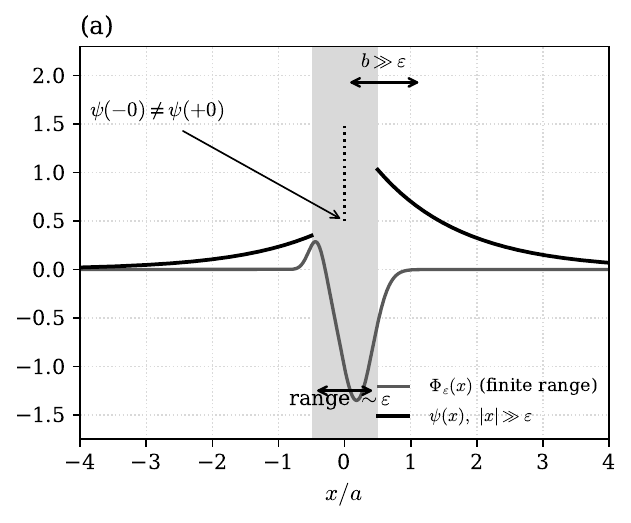}
\includegraphics
[width=0.475\textwidth,clip,angle=-0]{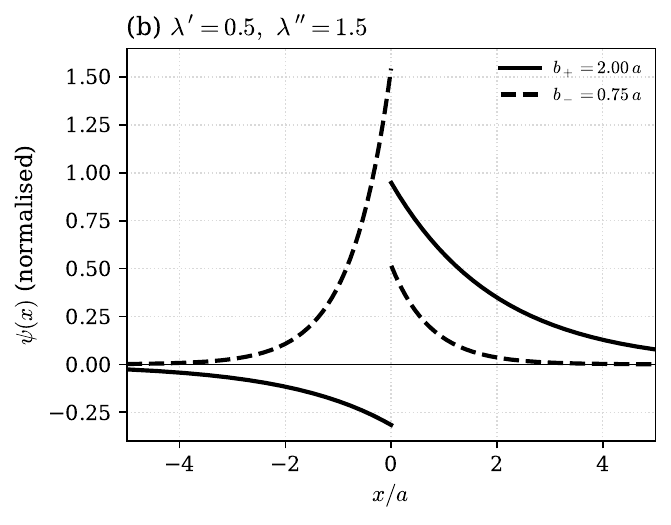}
}
\caption{(a) Schematic of a finite-range potential $\Phi_\varepsilon(x)$ (grey) and the wave function $\psi(x)$ of the $\delta-\delta'$ bound state (blue). All length scales of interest ($a,b$) exceed the range $\varepsilon$; the shaded region $|x|\lesssim\varepsilon$ is not resolved by the contact theory, and the wave function has different limits $\psi(\mp0)$. (b) Normalized wave functions of the two bound states of the $\delta-\delta'-\delta''$ model \eqref{Phi''} for $\lambda'=0.5$, $\lambda''=1.5$ (widths $b_\pm/a=2.00,\,0.75$).}\label{fig_schem}
\end{figure}

Consider a quantum particle of mass $m$ moving in a one-dimensional singular $\delta-\delta'$ (pseudo)potential \cite{Gadella2009}
\begin{eqnarray}\label{Phi+Phi'}
\Phi(x)=-g\delta(x)+g'\delta'(x),
\end{eqnarray}
where $\delta'(x)=\frac{d}{dx}\delta(x)$; $g=\frac{1}{ma}>0$ is conventionally related to the width of a symmetric bound state $a$, and $g'=\frac{\lambda'}{m}$ with $\lambda'$ being an arbitrary dimensionless constant ($\hbar=1$ throughout). In any sense, the function (\ref{Phi+Phi'}) cannot be a true potential. It is rather a caricature that models the finite-range effects on particle motion. Passing to momentum space $\psi(x)=\int_pe^{ipx}c_p$ (from now on $\int_p=\int^{\infty}_{-\infty}\frac{dp}{2\pi}$), where the matrix elements of the potential read
$\langle p|\Phi|p'\rangle=-g+g'i(p-p')$, we can find the
solution of the Schr\"odinger equation for the Fourier transform of the bound-state (with energy $\epsilon_b=-\frac{1}{2mb^2}$) wave function
\begin{eqnarray}\label{c_p}
c_p=\frac{c-c'ip}{p^2+b^{-2}}.
\end{eqnarray}
Two constants must satisfy a system of coupled linear equations
\begin{eqnarray}\label{c_c'}
c=2m\int_p\frac{gc+g'c'p^2}{p^2+b^{-2}}, \ \ c'=2m\int_p\frac{g'c}{p^2+b^{-2}},
\end{eqnarray}
(while obtaining these equations, we treated the integral $\int_p\frac{p}{p^2+b^{-2}}=0$ in the principal-value sense). Using Eq.~(\ref{c_p}), one can revert to coordinate representation and obtain $\psi(x)$. Not being interested in the value of the wave function exactly at $x=0$, it is straightforward to show that $\psi(x)$ is a well-defined function from both sides of the origin with $\psi(\pm 0)$ finite, although different. Furthermore, the wave function $\psi(x)$ is square-integrable over the entire line $x\in (-\infty, \infty)$ (with the inclusion of the $x=0$ point). The derivative $\psi'(x)$ with $c_p$ given by (\ref{c_p}) is again a good function for all $x$s except the origin, where it demonstrates a $\delta$-like divergence. Therefore, by excluding the $x=0$ point, we are left with a well-defined theory. In momentum space, it is equivalent to dropping the divergent term in the derivative,
\begin{eqnarray*}\label{}
\psi'(x)=\int_pe^{ipx}\frac{cip+c'p^2}{p^2+b^{-2}}=c'\delta(x)+\int_pe^{ipx}\frac{cip-c'b^{-2}}{p^2+b^{-2}}\to\int_pe^{ipx}\frac{cip-c'b^{-2}}{p^2+b^{-2}}, \ \ (x\neq 0)
\end{eqnarray*}
where the last integral is finite. Formally, the wavefunction redefinition procedure is performed by subtracting the leading-order large-momentum asymptotics from the integrand. Physically, this can be viewed as the quantum mechanics of a particle moving in a short-range potential with all observable length scales much larger [see Fig.~\ref{fig_schem}(a)] than the range of the potential.
In this case, we do not care about the shaded region in Fig.~\ref{fig_schem}(a) near the origin, because both the bound-state energy of a particle and its collision energy in the scattering solutions are too small to `feel' all details of the potential. The Fourier transform of \eqref{c_p} explicitly yields,
$\psi(x)=\frac{b}{2}\,e^{-|x|/b}\Big[c+\frac{c'}{b}\,\mathrm{sgn}\,x\Big]$, so that the term $c'\delta(x)$ is dropped in $\psi'(x)$. For the $\delta-\delta'$ potential $c'=\lambda' b\,c$ [see (\ref{c_c'_alg}) below] and $\psi(x)\propto e^{-|x|/b}(1+\lambda'\,\mathrm{sgn}\,x)$ with $\psi(+0)/\psi(-0)=(1+\lambda')/(1-\lambda')$, a ratio that coincides with the one dictated by the Kurasov connection matrix \cite{Kurasov1996}. The adopted procedure is somewhat similar to the ultraviolet (UV) cutoff regularization in quantum field theory \cite{Georgi1993,Burgess2007} and the physics of ultra-cold atomic gases \cite{Bloch2008,Braaten2006}. In the latter case, the inverse range of the potential serves as the momentum UV cutoff. The first equation in (\ref{c_c'}) contains a divergent integral. For its regularization, let us use the same procedure we adopted for the wave function: subtract the leading-order UV asymptotics from the integrand, i.e.
\begin{eqnarray*}\label{}
\int_p\frac{gc+g'c'p^2}{p^2+b^{-2}}\to\int_p\left\{\frac{gc+g'c'p^2}{p^2+b^{-2}}-g'c'\right\}=\int_p\frac{gc-g'c'b^{-2}}{p^2+b^{-2}}.
\end{eqnarray*}
One can obtain the very same result by utilizing the dimensional regularization \cite{tHooft1972,Phillips1998}, or considering a system with one-particle dispersion $\frac{p^2}{2m}\left|\frac{p}{\Lambda}\right|^{\eta}$, where $\Lambda$ is an additional momentum scale, and with $\eta>1$ chosen to provide the convergence of the integral. Then, analytically continuing the result in the complex $\eta$-plane, we may land at the $\eta=0$ point. Anyway, all these procedures are merely ways to conceal divergences in the integrals in a more sophisticated manner. Importantly, they all yield the same final result for equations (\ref{c_c'})
\begin{eqnarray}\label{c_c'_alg}
c=\frac{b}{a}c-\frac{\lambda'}{b}c', \ \ c'=\lambda'bc,
\end{eqnarray}
(here and below the lengths $b,a$ are used in units in which the integrals $\int_p1/(p^2+b^{-2})=b/2$ and $\int_p p^2/(p^2+b^{-2})\to-1/(2b)$ appear; see Appendix).
Solving this homogeneous system, we obtain the width of the bound state, $\frac{b}{a}=1+\lambda'^2$ (in terms of the original parameters, $\epsilon_b=-mg^2/[2(1+m^2g'^2)^2]$), in full agreement with the calculations of Ref.~\cite{Gadella2009}. In this way, one can argue the efficiency of the presented leading-order divergences-subtraction procedure at least for the case of the $\delta-\delta'$ potential.

The form of $\Phi(x)$ presented in Eq.~(\ref{Phi+Phi'}) is not the most general one that supports the solution (\ref{c_p}). Indeed, we can freely add to the matrix element of the potential $\langle p|\Phi|p'\rangle$ the term $g''pp'$, which refers to the so-called $\delta''$-pseudopotential
\begin{eqnarray}\label{Phi''}
\Delta\Phi(x)=-g''\frac{d}{dx}\delta(x)\frac{d}{dx}.
\end{eqnarray}
The Schr\"odinger equation for a particle moving only in the $\Delta\Phi(x)$ potential is known \cite{Kurasov1998,Cheon1999,AlHashimi2022} to support a fully anti-symmetric bound state. The latter is crucial for modeling a contact interaction among identical fermions. Furthermore, there is an {\it exact} duality \cite{Girardeau1960,Cheon1999,Valiente2020} in one dimension between an arbitrary number of bosons with contact $\delta$-interaction and spinless fermions with the two-body $\delta''$-potential. The latter allows the perturbative treatment of strongly interacting bosons in terms of weakly interacting fermions \cite{Sekino2018,Pastukhov2020,Sekino2021,Granet2022} and vice versa. A standard treatment of the UV divergences for this potential assumes a finite-momentum cutoff regularization, even in higher dimensions. Here, however, we will show that the proposed minimal subtraction scheme is also capable of curing the divergence problem. By adding the term (\ref{Phi''}) to the initial Hamiltonian, one only slightly modifies the second equation in the system (\ref{c_c'})
\begin{eqnarray}\label{c_c'_2}
c=2m\int_p\frac{gc+g'c'p^2}{p^2+b^{-2}}, \ \ c'=2m\int_p\frac{g'c-g''c'p^2}{p^2+b^{-2}},
\end{eqnarray}
for constants $c$ and $c'$. After carrying out the integrations (with the subtraction of UV divergences), we obtain
\begin{eqnarray}\label{c_c'_alg_2}
c=\frac{b}{a}c-\frac{\lambda'}{b}c', \ \ c'=\lambda'bc+\frac{a''}{b}c',
\end{eqnarray}
instead of Eqs.~(\ref{c_c'_alg}) (here the $\delta''$-coupling is parametrized as follows $g''=\frac{a''}{m}$). The solution of (\ref{c_c'_alg_2}) suggests two bound states. This is not surprising, because without the $\delta'$-interaction, the pseudopotential $-g\delta(x)-g''\frac{d}{dx}\delta(x)\frac{d}{dx}$ is an even function of particle position, and therefore, separately supports an even bound state with energy $-\frac{1}{2ma^2}$, and for all positive $g''$s the odd one with eigenvalue $-\frac{1}{2ma''^2}$. The $\delta'$-interaction breaks the parity symmetry, hybridizing these two eigenstates. The appropriate eigenvalues $\epsilon_{\pm}=-\frac{1}{2mb^2_{\pm}}$ with
\begin{eqnarray}\label{b_pm}
\frac{b_{\pm}}{a}=\frac{1+\lambda'^2+\lambda''}{2}\pm\sqrt{\left[\frac{1+\lambda'^2+\lambda''}{2}\right]^2-\lambda''},
\end{eqnarray}
(here $\lambda''=a''/a$) are given by a solution of the quadratic equation. Clearly, there are two well-defined bound states for positive $\delta''$-couplings, with one vanishing when $g''\le 0$. The wave functions of this type are presented in Fig.~\ref{fig_schem}(b).

It is instructive to consider the impact of the $\delta''$-interaction on the scattering states. Fixing the collision energy of the particle as $\frac{k^2}{2m}$, it is straightforward to see that the scattering wave function in momentum representation reads
\begin{eqnarray}\label{c_p_scatt}
c_p=2\pi\delta(p-k)+\frac{f_p}{p^2-k^{2}-i0_+},
\end{eqnarray}
where $f_p$ is the scattering amplitude, and a small negative imaginary part in the denominator correctly specifies the scattering solution in the form of an outgoing 'spherical' wave (linear combination of $e^{ikx}$ and $e^{-ikx}$ with equal coefficients) moving from the potential center. Using this `$i0_+$'-prescription, one obtains the well-known asymptotic behavior of the scattering wave function $\psi(x<0)=e^{ikx}+r_ke^{-ikx}$ and $\psi(x>0)=t_ke^{ikx}$. The reflection $r_k$ and transmission $t_k$ amplitudes
\begin{eqnarray}\label{r_t_def}
r_k=\frac{if_{-k}}{2k}, \ \ t_k=1+\frac{if_{k}}{2k},
\end{eqnarray}
are directly related to the on-shell scattering amplitude. To find an equation for the off-shell scattering amplitude $f_p$
\begin{eqnarray}\label{f_p}
f_p=-2m\langle p|\Phi|k\rangle-\int_{p'}\frac{2m\langle p|\Phi|p'\rangle f_{p'}}{p'^2-k^{2}-i0_+},
\end{eqnarray}
it is enough to plug the ansatz (\ref{c_p_scatt}) into the Schr\"odinger equation. Taking into account the simplicity of the matrix element $\langle p|\Phi|p'\rangle$, we readily guess the solution for the scattering amplitude $f_p=f-ipf'$. The subsequent substitution in Eq.~(\ref{f_p}) leaves us with a system of two coupled linear equations for the constants $f$ and $f'$. Likewise, a situation in the system (\ref{c_c'_2}), two divergent coefficients were regularized using the minimal subtraction procedure, and after somewhat lengthy calculations, we obtained the reflection and transmission amplitudes
\begin{eqnarray}\label{r_t_k}
r_k=-\frac{1+2\lambda'i\hat{k}+\lambda''\hat{k}^2}{1+(1+\lambda'^2+\lambda'')i\hat{k}-\lambda''\hat{k}^2}, \ \ t_k=\frac{(1-\lambda'^2-\lambda'')i\hat{k}}{1+(1+\lambda'^2+\lambda'')i\hat{k}-\lambda''\hat{k}^2},
\end{eqnarray}
(here, for brevity, we introduced dimensionless $\hat{k}=ka$). It is straightforward to demonstrate that the condition $|r_k|^2+|t_k|^2=1$ is always satisfied. Furthermore, one can be convinced of the self-adjointness of the constructed contact pseudopotential by calculating the wave function $\psi(\pm 0)$ and its derivative $\psi'(\pm 0)$ from both sides of the origin. The resulting matrix setting the boundary conditions is of the Kurasov form \cite{Kurasov1996}. Additional proof of the hermiticity of the presented model with contact pseudopotential is the orthogonality of bound states [see Fig.~\ref{fig_schem}(b)] corresponding to two different widths (\ref{b_pm}), which can be directly checked. The set of points in parameter space where the pseudopotential is totally reflective is determined by the parabola $1-\lambda'^2-\lambda''=0$. The limit \cite{Gadella2009} of $\delta-\delta'$-potential ($\lambda''=0$) is reproduced by Eqs.~(\ref{r_t_k}) justifying the adopted divergence-subtraction procedure. An essential feature of the obtained reflection and transmission amplitudes is the large-colliding-energy ($\hat{k}\gg 1$) behavior. In this limit, $t_k$ vanishes, while $r_k\to 1$, providing a complete reflection from the scattering center, which is clearly confusing. Partially, this shortcoming is already present in the case of the $\delta-\delta'$-pseudopotential: $|t_{\infty}|=\frac{1-\lambda'^2}{1+\lambda'^2}$, i.e., less than 1. The reason for these inconsistencies lies in the effective-field-theory character of the adopted approach. Neglecting the microscopic details of the potential and even its range, we restrict our consideration only to the low-energy limit. This means that the results obtained for the scattering properties are valid for particle momenta much smaller than the inverse range of the realistic potential. The second reason is that the inclusion of the $\delta''$-interaction in the form (\ref{Phi''}) is incomplete in the Wilson-Polchinski sense \cite{Wilson1971, Polchinski1984}, which requires taking into account at least all operators of the same order of magnitude (relevance). In our case, the latter means including terms of order $p^2$ and $p'^2$ in the matrix element $\langle p|\Phi|p'\rangle$ of the potential.

\section{Further generalizations}
Excluding the $x=0$ point, we can further speculate about throwing away not only $\psi(0)$ and its divergent first derivative $\psi'(0)$, but also all other higher derivatives. In other words, divergences of the form $\int_p\frac{p^ne^{ipx}}{p^2+b^{-2}}$ (with integer $n$) in the wave function can be treated by subtracting the $\delta$-function and all its derivatives. It particularly means that we can extend our analysis to the most general local potential
\begin{eqnarray}\label{Phi_gen}
\langle p|\Phi|p'\rangle=\sum_{n,n'\ge 0}g_{nn'}p^n(p')^{n'},
\end{eqnarray}
with an arbitrary number of couplings $g_{nn'}$ that satisfy the hermicity condition $g^{*}_{nn'}=g_{n'n}$. Time-reversal invariance requires $g_{nn'}^*(-1)^{n+n'}=g_{nn'}$, i.e.\ $g_{nn'}$ is real for even and purely imaginary for odd $n+n'$. For the factorizing couplings $g_{nn'}=g^*_{n}g_{n'}$, matrix element (\ref{Phi_gen}) reduces to that for separable potential. Focusing on the scattering solutions (\ref{c_p_scatt}), from (\ref{Phi_gen}), one can easily guess an ansatz for the off-shell scattering amplitude (\ref{f_p})
\begin{eqnarray}\label{f_ansatz}
f_p=\sum_{l\ge 0}\tilde{f}_{l}\,p^l,
\end{eqnarray}
with the energy-dependent ($k$-dependent) expansion coefficients $\tilde{f}_{l}$ satisfying a system of linear algebraic equations
\begin{eqnarray}\label{f_l}
\tilde{f}_n=-2m\sum_{n'\ge 0}g_{nn'}k^{n'}-\frac{im}{k}\sum_{n'+l=\textrm{even}}g_{nn'}\tilde{f}_{l}\,k^{n'+l},
\end{eqnarray}
where the double sum runs over even values of the indices sum. Being interested in the on-shell magnitude of $f_k$, which determines the reflection and transmission amplitudes (\ref{r_t_def}), it is instructive to introduce even (odd) $f^{e}_k$ ($f^{o}_k$) partial contributions: $f^{e}_k=\sum_{l=\textrm{even}}\tilde{f}_{l}\,k^l$ ($f^{o}_k=\sum_{l=\textrm{odd}}\tilde{f}_{l}\,k^l$). These two functions can be found from (\ref{f_l}) in the closed form
\begin{eqnarray}\label{r_t_k_gen}
r_k=-\frac{i(\hat{g}^{ee}_k+\hat{g}^{eo}_k-\hat{g}^{oe}_k-\hat{g}^{oo}_k)}{(1+i\hat{g}^{ee}_k)(1+i\hat{g}^{oo}_k)+\hat{g}^{eo}_k\hat{g}^{oe}_k}, \ \ t_k=\frac{(1-i\hat{g}^{eo}_k)(1-i\hat{g}^{oe}_k)+\hat{g}^{ee}_k\hat{g}^{oo}_k}{(1+i\hat{g}^{ee}_k)(1+i\hat{g}^{oo}_k)+\hat{g}^{eo}_k\hat{g}^{oe}_k},
\end{eqnarray}
after introducing four generalized energy-dependent dimensionless couplings
\begin{eqnarray}\label{hat_g_k}
\hat{g}^{ee}_k=\frac{m}{k}\sum_{n=\textrm{even}}\sum_{n'=\textrm{even}}g_{nn'}k^{n+n'}, \ \ \hat{g}^{eo}_k=\frac{m}{k}\sum_{n=\textrm{even}}\sum_{n'=\textrm{odd}}g_{nn'}k^{n+n'},\nonumber\\ \hat{g}^{oe}_k=\frac{m}{k}\sum_{n=\textrm{odd}}\sum_{n'=\textrm{even}}g_{nn'}k^{n+n'},\ \ \hat{g}^{oo}_k=\frac{m}{k}\sum_{n=\textrm{odd}}\sum_{n'=\textrm{odd}}g_{nn'}k^{n+n'},
\end{eqnarray}
directly originating from the matrix element of potential energy (\ref{Phi_gen}). Using (\ref{r_t_k_gen}), it is straightforward to demonstrate the fulfillment of the unitarity condition $|r_k|^2+|t_k|^2=1$ (for Hermitian $g_{nn'}$, we have also verified \ref{r_t_k_gen} against a direct numerical solution of (\ref{f_l}) for random Hermitian $5\times 5$ coupling matrices). Results for $\delta-\delta'-\delta''$ pseudo-potential are readily reproduced from (\ref{r_t_k_gen}) and (\ref{hat_g_k}) by taking $\hat{g}^{ee}_k=-1/\hat{k}$, $\hat{g}^{oe}_k=-\hat{g}^{eo}_k=i\lambda'$ and $\hat{g}^{oo}_k=\lambda''\hat{k}$. It appears that a contact $\delta-\delta'-\delta ''$ interaction is the minimal realization, with at most two bound states, of the most general family of contact pseudo-potentials (\ref{Phi_gen}). Depending on the number of introduced couplings $g_{nn'}$, the latter can, in principle, incorporate an arbitrary number of bound states. To reveal them, one should solve the appropriate Schr\"odinger equation for a particle moving in the potential (\ref{Phi_gen}), searching for negative eigenvalues or calculating zeroes of the denominator in (\ref{r_t_k_gen}) after replacement $k\to i/b$ (with $b$ being the bound-state width).

\begin{figure}
\centerline{
\includegraphics
[width=0.475\textwidth,clip,angle=-0]{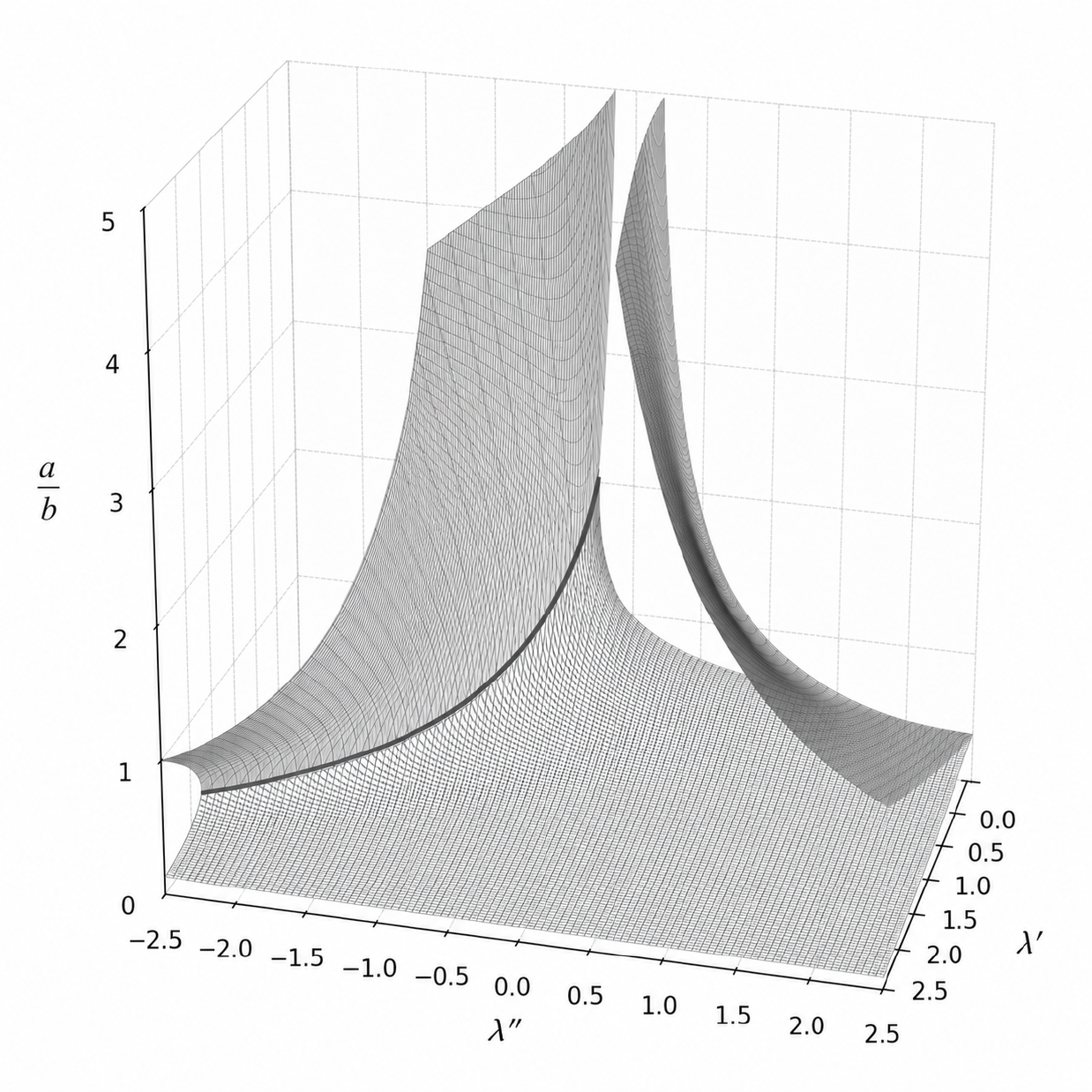}
\includegraphics
[width=0.475\textwidth,clip,angle=-0]{
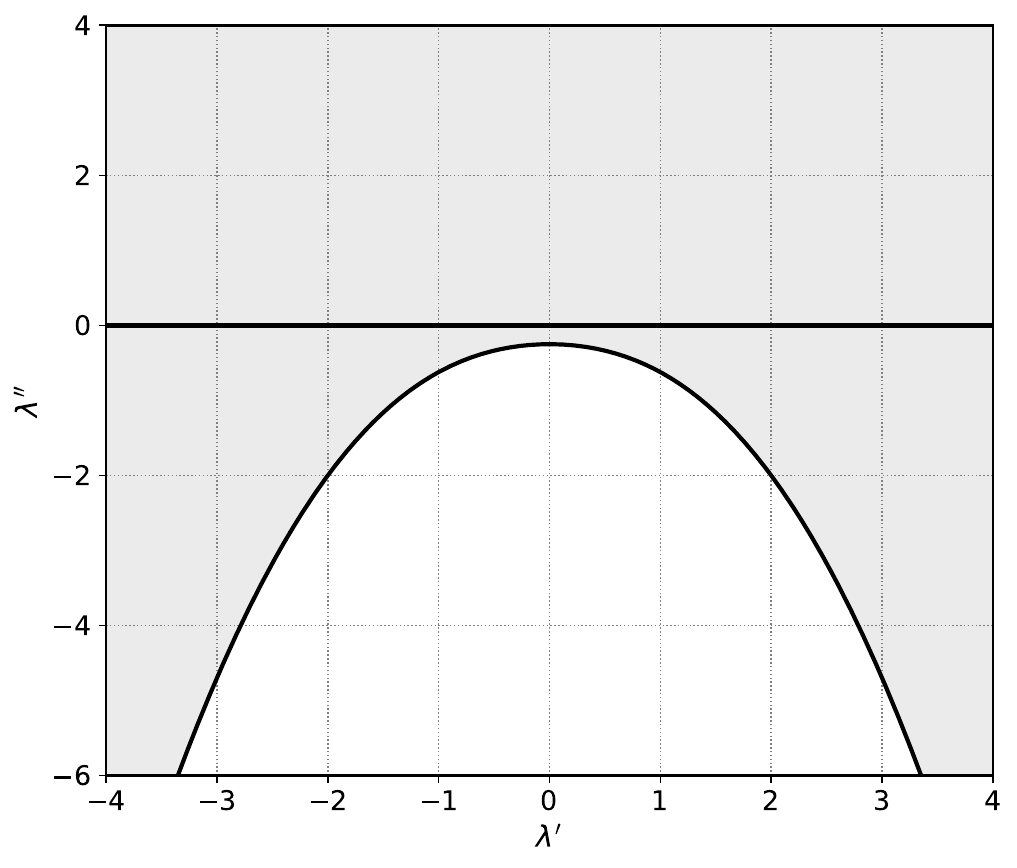}
}
\caption{Left panel: Surfaces depicting the inverse widths $a/b$ of two bound-state energies for a full $\delta-\delta'-\delta''$-model. Right panel: Regions of existence of two solutions (gray color), one solution (black lines), and no solutions (white area).}\label{surfices_fig}
\end{figure}

The relation of the contact $\delta-\delta'$-pseudopotential to a realistic potential $\Phi(x)$ can be realized by requiring \cite{Golovaty2010,Calcada2014} $\int dx\Phi(x)=-g$, $\int dx x\Phi(x)=-g'$, (with all higher ``moments'' of $x$ kept zero at least asymptotically). To take into account the $\delta''$-interaction, one needs to go further, setting another condition $\int dxx^2\Phi(x)=g''$ on the potential energy function. Then, for the matrix element of $\Phi$, one obtains $\langle p|\Phi|p'\rangle=-g+g'i(p-p')-\frac{g''}{2}(p-p')^2$. Note that the last term differs from the model considered in Section II. In particular, it involves an additional term that is quadratically dependent on the momentum $p$ in the Fourier transform (\ref{c_p}) of the particle wave function. The scattering properties of this system can be understood using the general scheme presented above. In addition to $g_{00}=-g$, $g_{10}=-g_{01}=ig'$ and $g_{11}=g''$, the generic potential (\ref{Phi_gen}) provides two new terms with couplings $g_{02}=g_{20}=-g''/2$. In general, counting the operators up to order $p^2$, one is left with \emph{four} real independent couplings: $g_{00},g_{10},g_{11},g_{20}=g_{02}$. Two models discussed here are the three-parameter slices $g_{20}=0$ (UV-incomplete model of Sec.~II) and $g_{20}=-g_{11}/2$ (the moment-matched model with reference to realistic potential). The latter is therefore not the unique `complete' extension. Recalculating the reflection and transmission amplitudes for this modified (full) $\delta-\delta'-\delta''$ model, we obtain
\begin{eqnarray}\label{r_t_k_new}
r_k=-\frac{1+2\lambda'i\hat{k}+2\lambda''\hat{k}^2}{1+(1+\lambda'^2+\lambda'')i\hat{k}+\lambda''^2i\hat{k}^3}, \ \ t_k=\frac{(1-\lambda'^2-\lambda''-\lambda''^2\hat{k}^2)i\hat{k}}{1+(1+\lambda'^2+\lambda'')i\hat{k}+\lambda''^2i\hat{k}^3},
\end{eqnarray}
instead of (\ref{r_t_k}). Note that these new expressions are free of the pathological behavior at large $k$s. The reflection probability $|r_k|^2$ vanishes, while the transmission probability $|t_k|^2$ tends to unity in the ultraviolet. This leads to the conclusion that, to make the effective model well-defined, one must include perturbations of the same order of relevance, and accounting for only (\ref{Phi''}) is not enough. The problem also possesses at most two (by Descartes' rule of signs for a cubic equation with no quadratic term) bound states with inverse widths defined by the equation: $1-(1+\lambda'^2+\lambda'')a/b+\lambda''^2a^3/b^3=0$. In fact, we have found only a region in parameter space with a maximum of two solutions (see Fig.~\ref{surfices_fig}).
Except for the trivial case $\lambda''=0$, there is a line $(1+\lambda'^2 + \lambda'')^3 = 27\lambda''^2/4$, with a single bound state. Two positive roots exist if $1+\lambda'^2+\lambda''>0$ and $(1+\lambda'^2+\lambda'')^3>27\lambda''^2/4$. A few remarks are in order here. (i) Both for the UV-incomplete model \eqref{Phi''} and for the full model, the second bound state, with $a/b\simeq \sqrt{1+\lambda'^2+\lambda''}/|\lambda''|$ (full) or $a/b\simeq (1+\lambda'^2+\lambda'')/\lambda''$ (model from Sec.~II) as $\lambda''\to0$, has a width $b\sim|\lambda''|a$. For a class of realistic potentials with range $\varepsilon$ and coupling $g''\sim\varepsilon^2 g$, i.e. $\lambda''\sim\varepsilon^2/a^2\ll1$, the lower state has $b\lesssim\varepsilon$ and lies outside the domain of applicability of the contact description; it is an ultraviolet artifact, while the shallow state $b\simeq a(1+\lambda'^2+\lambda'')$ is the physical one. (ii) In the 'white' region in the right panel of Fig.~\ref{surfices_fig}, the cubic equation has, besides one negative real root, a complex-conjugate pair with positive real part. The corresponding poles of $t_k$ lie in the upper half of the complex $\hat{k}$-plane at $\mathrm{Re}\,\hat{k}\neq 0$. They cannot correspond to eigenvalues of a self-adjoint energy-independent Hamiltonian. This is consistent with the fact that the boundary-condition matrix of the full model does depend on $k$: the model possesses an energy-dependent effective interaction, and such poles are an indication that the description fails at $|\hat{k}|\sim|\lambda''|^{-1/2}$ for large negative $\lambda''$.

\begin{figure}[h!]
\centerline{
\includegraphics
[width=0.475\textwidth,clip,angle=-0]{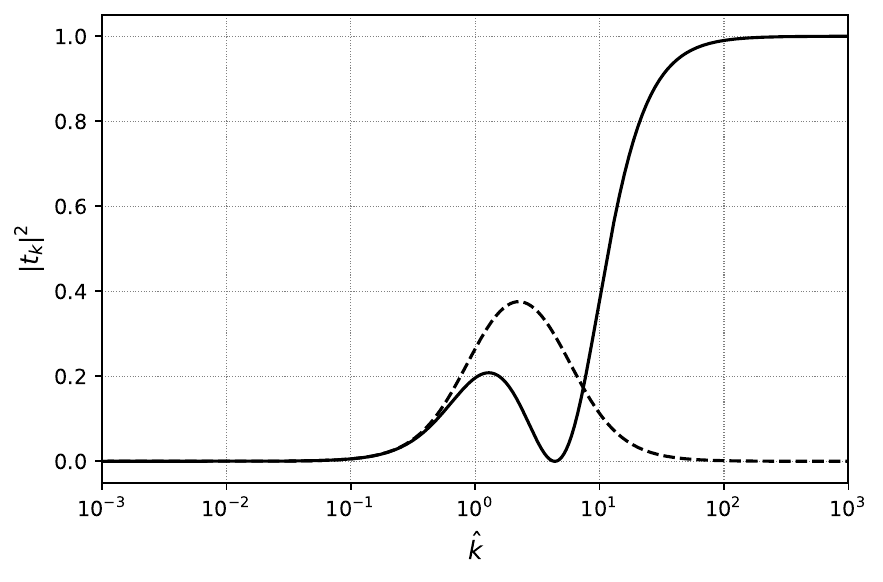}
\includegraphics
[width=0.475\textwidth,clip,angle=-0]{
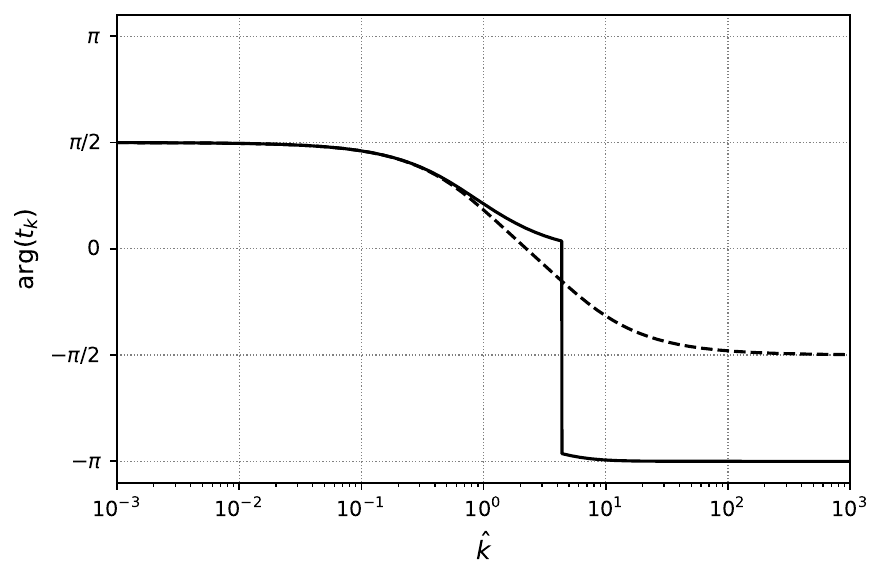}
}
\centerline{
\includegraphics
[width=0.475\textwidth,clip,angle=-0]{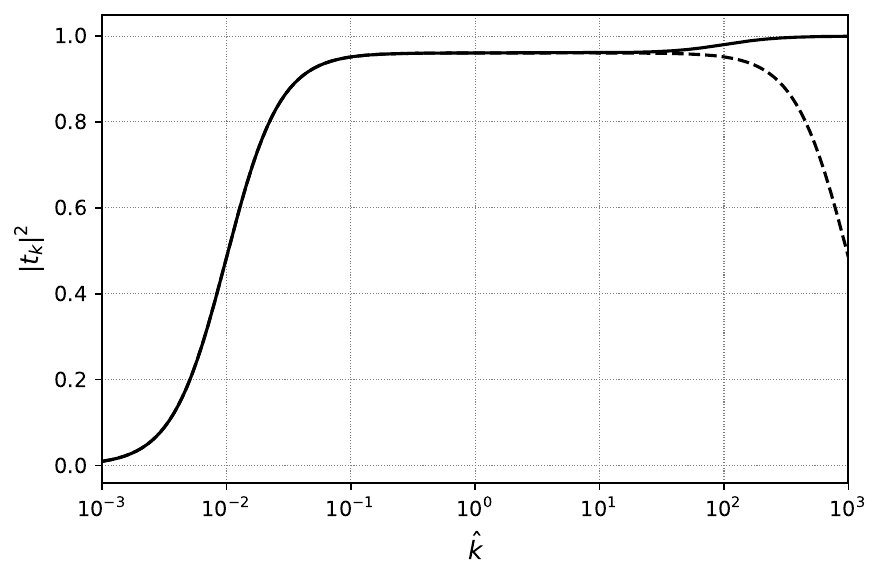}
\includegraphics
[width=0.475\textwidth,clip,angle=-0]{
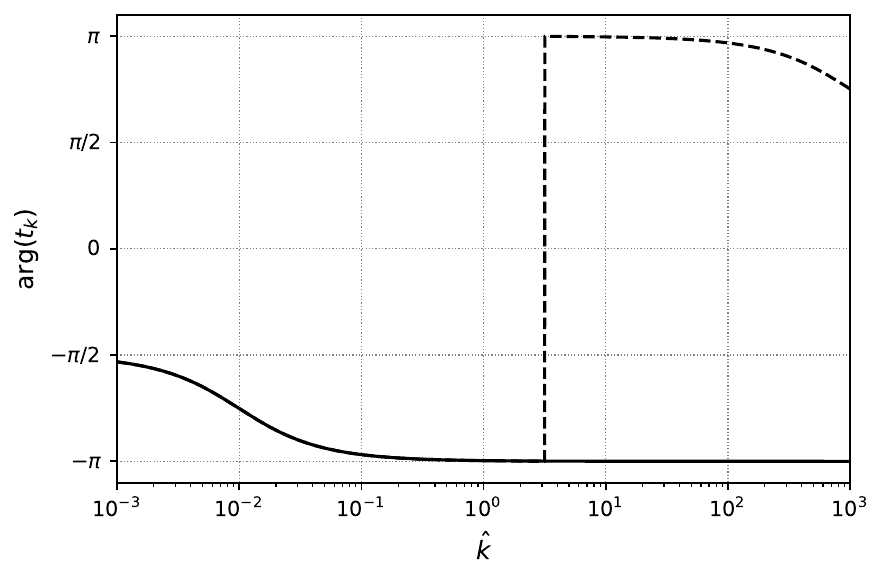}
}
\centerline{
\includegraphics
[width=0.475\textwidth,clip,angle=-0]{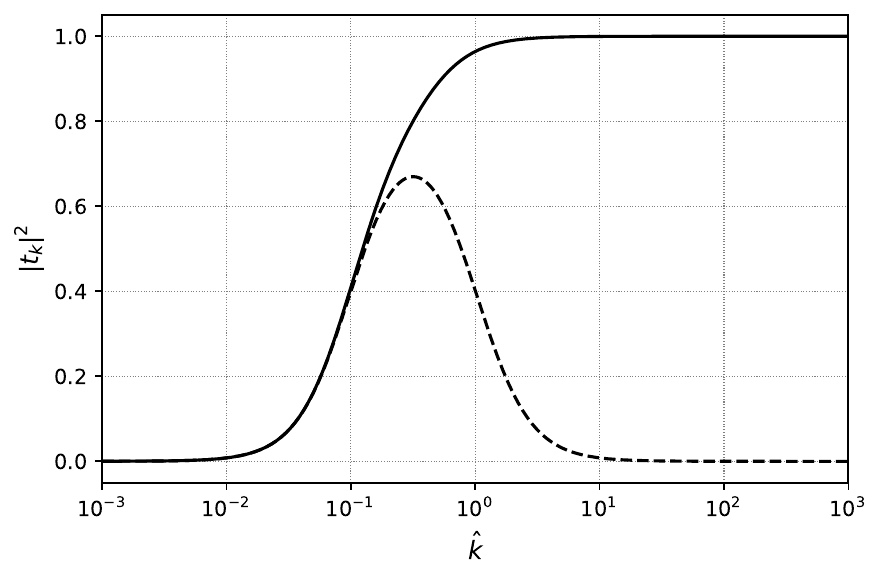}
\includegraphics
[width=0.475\textwidth,clip,angle=-0]{
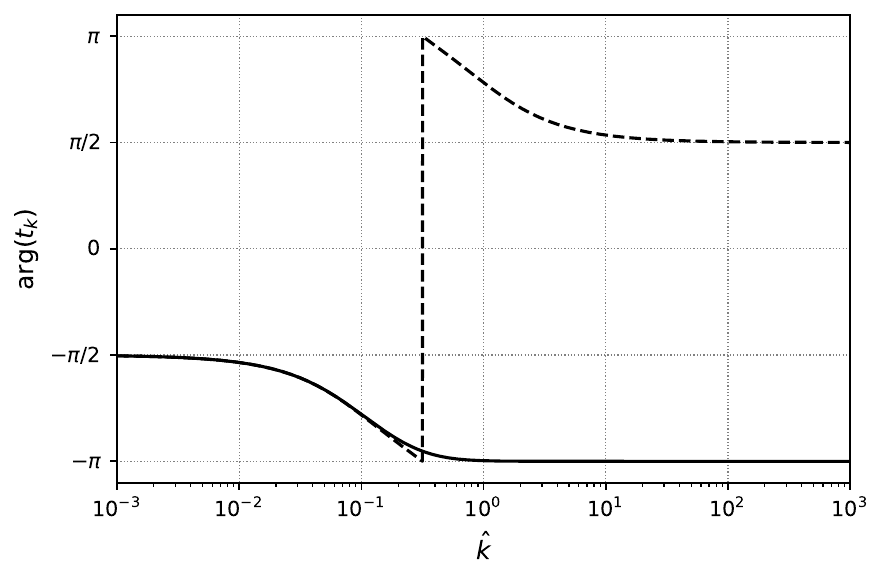}
}
\caption{The energy dependence $\hat{k}=ka$ (where $k=\sqrt{2mE}$) of transmission probabilities (left) and phase shifts (right) for various sets of coupling parameters, from top to bottom: $\lambda'=0.2$, $\lambda''=0.2$; $\lambda'=10$, $\lambda''=0.1$; $\lambda'=0.1$, $\lambda''=10$. Solid lines correspond to the full model characterized by Eq.~(\ref{r_t_k_new}), while dashed lines correspond to the UV-incomplete model with amplitudes (\ref{r_t_k}).}\label{transmission_fig}
\end{figure}

For visualization of the peculiarities of scattering states described by reflection and transmission amplitudes Eq.~(\ref{r_t_k_new}), we have plotted in Fig.~\ref{transmission_fig}
the energy dependence of the tunneling probability $|t_k|^2$ and the wave-function phase shift $\arg (t_k)$ of the transmitted wave. For comparison, the appropriate observables were depicted (dashed lines) in a case of the incomplete model (\ref{r_t_k}). The parameters of the full $\delta-\delta'-\delta''$-potential were chosen as $\lambda'=0.2$ and $\lambda''=0.2$ for the top two figures. The obtained behavior of $|t_k|^2$ is typical for all comparative in magnitudes $\lambda'$ and $\lambda''$: at low energies there is a local maximum alternating by the minimum. For this set, $\lambda'=\lambda''=0.2$, the minimum is located at $\hat{k}=\sqrt{1-\lambda'^2-\lambda''}/\lambda''\approx 4.36$, where $t_k$ is exactly zero, and the high-energy plateau is reached only for $\hat{k}\gg1/\lambda''$. At high energies of the incoming particle, the curve asymptotically touches the $|t_k|^2=1$ line. The situation is quite different for $\lambda''\ll \lambda'$ case (see left middle graph in Fig.~\ref{transmission_fig}). In this case, the $\delta''$-part of the potential is effectively suppressed at low energies, and we observe a monotonic increase of the transmission probability until the curve reaches a plateau with a value of $|t_k|^2$ that is less than unity ($|t|^2\to[(1-\lambda'^2)/(1+\lambda'^2)]^2\approx 0.961$ for $\lambda'=10$). The latter behavior is a characteristic feature of the $\delta-\delta'$-pseudopotential. Of course, at high enough energies, the $|t_k|^2=1$ limit is reproduced. In the bottom-left figure, we present the square modulus of the transmission amplitude with dimensionless coupling parameters set to $\lambda'=0.1$ and $\lambda''=10$. For such $\lambda''\gg \lambda'$ case, the curve follows the above-described tendency more rapidly. Note that the described scenarios of the transmission probability behavior are in contrast to the UV-incomplete model with only $\delta''$ cross term present. Two curves coincide qualitatively in the low-energy limit only. The generic behavior of the wave-function phase shift can be understood from the graphs in the right-hand column in Fig.~\ref{transmission_fig}. At small $\lambda'$ and $\lambda''$, a smooth decrease at low energies is always accompanied by an abrupt phase jump (where $t_k$ changes sign). For two other sets of parameters, the phase smoothly decreases from $-\pi/2$ to $-\pi$. Again, the UV-incomplete model exhibits a completely different energy dependence of the transmitted wave-function phase [note that a trivial $2\pi$ jump is generated by the branch cut of $\arg (t_k)$].

For the generic model with $g_{20}=g_{02}\neq -g_{11}/2$, from expressions \eqref{r_t_k_gen} determining reflection and transmission probabilities, one has $\hat g^{ee}\simeq2mg_{20}\,k$, $\hat g^{oo}\simeq mg_{11}k$ at $k\to\infty$, so that $t_k\to\hat g^{ee}\hat g^{oo}/(-\hat g^{ee}\hat g^{oo})=-1$ and $r_k\to0$, independently of the ratio $g_{20}/g_{11}$. Thus the cure of the pathology is generic: the missing operators of relevance two are what matters, not the specific moment-matching relation $g_{20}=-g_{11}/2$. Beyond the Born level, the couplings $g,g',g''$ should be understood as renormalized (effective) parameters determined from low-energy scattering data, rather than literal moments of the bare potential: higher Born terms of a finite-range potential contribute power-divergent (cut-off dependent) corrections that are absorbed in them \cite{Phillips1998,Lepage1997,Zolotaryuk2010}.

\section{Summary and discussion}
In conclusion, we have calculated bound and scattering states of the one-dimensional particle moving in the contact $\delta-\delta'-\delta''$ pseudo-potential located at the origin. All calculations are based on the quantum-field-theory-inspired regularization procedure of subtracting ultraviolet divergences in momentum space. This scheme leads to a well-defined wave function and all its derivatives in coordinate representation on the entire line, except at $x=0$. Moreover, our procedure correctly reproduces previous results \cite{Gadella2009} for the $\delta-\delta'$ interaction obtained by a more sophisticated method. Being written in momentum space, the appropriate wave function allows for the further generalization of the contact potential by complementing it with the $p$-wave-type $\delta''$ term (with matrix element $\langle p|g''\delta''|p'\rangle=g''pp'$). This system has been previously studied in the literature \cite{Kurasov1998,Cheon1998,AlHashimi2022} and exhibits a counterintuitive (pathological) ultraviolet behavior: the particle's transmission coefficient tends to zero at high energies. We have shown that the successive modification of the model, which includes all relevant terms ($-g''p^2/2$ and $-g''p'^2/2$ in momentum space), fixes the issue. A full model has well-defined ultraviolet physics and exhibits at most two bound states. By extending the calculations to the most general contact pseudo-potential with an arbitrary number of couplings, we have shown that the considered $\delta-\delta'-\delta''$-system is the minimal model realizing this general case.

Several points deserve emphasis. First, Eqs.~\eqref{r_t_k_gen}-\eqref{hat_g_k} provide an explicit algebraic framework for generalizing the scattering problem to an arbitrary finite set of contact couplings. For real momenta, the unitarity of the $S$-matrix follows directly from the hermiticity of the coupling matrix, provided the corresponding sums are well defined. Second, the model of Sec.~II defines a genuine self-adjoint point interaction with energy-independent boundary conditions, whereas the full model has an energy-dependent boundary-condition matrix and should be interpreted as an effective low-energy description, valid for momenta much smaller than the inverse range of the underlying potential. Its high-energy transparency is a formal property of the chosen contact parametrization, rather than a universal physical prediction or a genuine ultraviolet completion. Third, for natural coupling strengths, the second bound state supported by the models, when it exists, has a characteristic momentum that exceeds the effective-theory cutoff and therefore lies outside the domain of validity of the contact description. It should consequently be regarded as an ultraviolet artifact rather than a physical prediction. Possible extensions include systems with several contact centers (periodic $\delta-\delta'-\delta''$ arrays \cite{Gadella2020}), many-body problems exploiting Bose-Fermi duality \cite{Cheon1999, Valiente2020}, and systematic comparisons with finite-range potentials fitted to the same low-energy scattering parameters.

\begin{center}
	{\bf Acknowledgements}
\end{center}
The work of O.H. was supported by Project 2025.07/0326 (No.~0126U002943) from the National Research Foundation of Ukraine.

\section*{Appendix: Minimal subtraction integrals}
\setcounter{equation}{0}\renewcommand{\theequation}{A\arabic{equation}}
With the prescription of Sec.~II (power divergences are discarded; equivalently, dimensional regularization), for integer $n\ge0$
\begin{align}
\int_p\frac{p^n}{p^2+b^{-2}}&=\begin{cases}(-1)^{n/2}\,/(2b^{n-1}),& n\ \text{even},\\ 0,& n\ \text{odd},\end{cases}\\
\int_p\frac{p^n}{p^2-k^2-i0^+}&=\begin{cases}i\,k^{n-1}/2,& n\ \text{even},\\ 0,& n\ \text{odd}.\end{cases}
\end{align}
The first follows from $p^{2j}/(p^2+b^{-2})=\text{polynomial}+(-b^{-2})^j/(p^2+b^{-2})$ and $\int_p(p^2+b^{-2})^{-1}=b/2$; the second likewise with $\int_p(p^2-k^2-i0^+)^{-1}=i/(2k)$. Inserting the second into Eq.~(\ref{f_p}) with $f_p=\sum_l\tilde f_lp^l$ gives (\ref{f_l}). For bound states, $c_p=P(p)/(p^2+b^{-2})$ with a polynomial $P$ and the same rules give the secular equation $\det|1+2m\,G\,J|=0$ [with $G_{nn'}=g_{nn'}$ and $J_{nn'}=\int_pp^{n+n'}/(p^2+b^{-2})$], whose evaluation for the three models gives: $(1+\lambda'^2)a/b-1=0$ for $\delta-\delta'$; $\lambda''a^2/b^2-(1+\lambda'^2+\lambda'')a/b+1=0$ for UV-incomplete model (\ref{Phi''}), equivalent to (\ref{b_pm}); and the cubic equation for the full model.

\end{document}